\documentclass[aps,prb,twocolumn,superscriptaddress,showpacs]{revtex4-2}

\usepackage[utf8]{inputenc}

\usepackage{array}
\usepackage{amsmath}
\usepackage{graphicx}
\usepackage{epstopdf}
\usepackage{color}
\usepackage{amsfonts}
\usepackage{subfigure}
\usepackage{amssymb}
\usepackage{graphicx}
\usepackage{makecell}
\usepackage[colorlinks,citecolor=blue]{hyperref}
\usepackage{changes}
\def\ket#1{\mathinner{|{#1}\rangle}}

\newcommand{\onecolm}{
  \end{multicols}
  \vspace{-3.5ex}
  \noindent\rule{0.5\textwidth}{0.1ex}\rule{0.1ex}{2ex}\hfill
}
\newcommand{\twocolm}{
  \hfill\raisebox{-1.9ex}{\rule{0.1ex}{2ex}}\rule{0.5\textwidth}{0.1ex}
  \vspace{-4ex}
  \begin{multicols}{2}
}

\begin{document}

\title{Universal mechanism for entanglement phase transitions in the no-click limit}

\author{Shan-Zhong Li}
\affiliation {Key Laboratory of Atomic and Subatomic Structure and Quantum Control (Ministry of Education), Guangdong Basic Research Center of Excellence for Structure and Fundamental Interactions of Matter, School of Physics, South China Normal University, Guangzhou 510006, China}
\affiliation {Guangdong Provincial Key Laboratory of Quantum Engineering and Quantum Materials, Guangdong-Hong Kong Joint Laboratory of Quantum Matter, Frontier Research Institute for Physics, South China Normal University, Guangzhou 510006, China}

\author{Zhi Li}
\email[Corresponding author: ]{lizphys@m.scnu.edu.cn}
\affiliation {Key Laboratory of Atomic and Subatomic Structure and Quantum Control (Ministry of Education), Guangdong Basic Research Center of Excellence for Structure and Fundamental Interactions of Matter, School of Physics, South China Normal University, Guangzhou 510006, China}
\affiliation {Guangdong Provincial Key Laboratory of Quantum Engineering and Quantum Materials, Guangdong-Hong Kong Joint Laboratory of Quantum Matter, Frontier Research Institute for Physics, South China Normal University, Guangzhou 510006, China}

\date{\today}

\begin{abstract}
We investigate how non-Hermitian Fermi-point pairs control steady-state entanglement scaling using the long-range Kitaev chain in the no-click limit. Through a Fisher-Hartwig analysis of block Toeplitz correlation matrices, we derive an analytical expression for the effective central charge. We find that each effective Fermi-point pair provides an additive contribution whose magnitude depends on the local spectral parameters. The resulting analytical predictions agree closely with numerical simulations. We further show that each effective Fermi-point pair contributes either $+1$ or $-1$ to the winding number. The absolute value of the winding number equals the number of pairs if and only if all contributions have the same sign. Our results clarify the connection between steady-state entanglement scaling and spectral structure and provide a practical means of tuning the effective central charge.
\end{abstract}

\maketitle

\section{Introduction}
Quantum entanglement has played a central role in condensed matter physics, statistical mechanics, and quantum information science. Its scaling with subsystem size serves as a powerful diagnostic of quantum phase transitions~\cite{GVidal2003,Amico2008,Calabrese2004}, a probe of topological properties~\cite{KAlexei2006,LMichael2006}, and a means of distinguishing various non-thermalizing phases~\cite{Nandkishore2015,Abanin2019}, while also providing a fundamental resource for quantum computation and metrology~\cite{Horodecki2009,Pezze2018}. Out of equilibrium, the growth of entanglement encodes the spreading of quantum information across a many-body system. In isolated systems, the entanglement entropy typically grows linearly in time and saturates to a volume law $S_l \propto l$, reflecting the ballistic propagation of quasiparticle pairs that carry quantum correlations throughout the system~\cite{Calabrese2005,Alba2017}.

When the system is coupled to an external environment and continuously monitored, the projective back-action of measurements competes with the unitary spreading of quantum information, giving rise to a measurement-induced phase transition (MIPT)~\cite{Cao2019,Skinner2019,Li2018,Li2019,Chan2019,Choi2020,Bao2020,Gullans2020,Jian2020,Fisher2023,Potter2022,Alberton2021,Ippoliti2021,Nahum2021,Koh2023,Szyniszewski2020,Turkeshi2020,Zhao2026,Yamamoto2023,Lunt2020,Szyniszewski2019,Chahine2024,Buchhold2021,Muller2022,Fleckenstein2022,Wang2023}. This transition separates a phase of unbounded entanglement growth from a phase in which the entanglement is suppressed to an area law. The MIPT was first identified in a continuously monitored free-fermion chain~\cite{Cao2019} and subsequently discovered in random unitary circuits subject to local projective measurements~\cite{Skinner2019,Li2018,Li2019}. The situation is more subtle for non-interacting fermions, where the existence of a MIPT hinges on the symmetry class. For fermions with $U(1)$ symmetry, numerical studies initially suggested a measurement-induced entanglement transition~\cite{Alberton2021}. Subsequent field-theoretic mappings, however, showed that the measurement-induced mass term drives the system into an area-law phase at any nonzero measurement strength, precluding a transition at finite monitoring~\cite{Poboiko2023,Fava2024}. For Majorana fermions, which possess only a $\mathbb{Z}_2$ parity symmetry, the different symmetry class removes the continuous protection in the effective nonlinear sigma model, and a MIPT at finite measurement strength survives~\cite{Fava2023}.

Entanglement in non-Hermitian systems has been studied through bipartite entropies~\cite{Guo2021,Lee2022,Lima2023,Liu2025,Xue2026,Chen2021,Chen2022,Chen2024}, entanglement spectra~\cite{Herviou2019,Chang2020}, and entanglement negativity~\cite{Lima2025}. A physical realization of non-Hermitian dynamics is provided by the no-click protocol in monitored systems, in which all quantum trajectories containing a detection event are discarded~\cite{Turkeshi2021,Biella2021,Kawabata2023,Turkeshi2023,Zhou2024,Li2025,Li2024,Li2024a}. In the gapless phase, quasiparticles are long-lived and the steady-state entanglement entropy exhibits a logarithmic scaling. In the gapped phase, entanglement is carried by quasiparticles with a finite lifetime that propagate ballistically but decay before traversing macroscopic distances, so that quantum correlations remain localized near the boundary and the entanglement obeys an area law~\cite{Turkeshi2023,LeGal2023}. Thanks to the analytic tractability of the non-Hermitian Hamiltonian in the no-click limit, one can precisely determine the critical point of the spectral transition and obtain the effective central charge $c_{\rm eff}$ of the steady-state entanglement entropy~\cite{Turkeshi2023}. This spectral-entanglement correspondence naturally raises a fundamental question: What determines the magnitude of the effective central charge?


In this work, we put forward the idea that, in the no-click limit, the steady-state entanglement scaling is controlled primarily by the number of Fermi-point pairs at which the imaginary part of the quasiparticle spectrum vanishes. Taking the non-Hermitian long-range Kitaev chain as a concrete example, we apply the Fisher--Hartwig theorem to show that each such pair contributes an independent singularity to the steady-state correlation matrix, and that the effective central charge naturally decomposes into a sum of contributions from the surviving Fermi-point pairs. We further derive a signed-counting relation between the winding number and the number of effective Fermi-point pairs. We analytically prove that each effective Fermi-point pair contributes either $+1$ or $-1$ to the winding number, so that $|w|\le N_p$. Equality holds if and only if all contributions have the same sign. We present an $N=2$ example illustrating this equality and an $N=3$ example demonstrating how contributions with opposite signs lead to $|w|<N_p$.


The remainder of this paper is organized as follows. Section~\ref{Sec.2} introduces the model and its spectral properties. Section~\ref{Sec.3} presents the entanglement dynamics and the effective central charge. Section~\ref{Sec.4} derives the signed-counting relation between the winding number and the effective Fermi-point pairs and compares coupling profiles with and without the equality $|w|=N_p$. Section~\ref{Sec.5} summarizes our results.

\section{Model and spectral analysis}\label{Sec.2}
We consider a generalized Kitaev chain with on-site dissipation under periodic boundary conditions~\cite{Zhou2024,Kitaev2001}
\begin{equation}\label{eq:Hgen}
\hat{H}= \frac{1}{2}\sum_{n=1}^{L}\Big[\sum_{r=1}^{N}J_r\big(\,\hat{c}_n^{\dagger}\hat{c}_{n+r}+\,\hat{c}_n\hat{c}_{n+r}+\mathrm{h.c.}\big)-2i\gamma\hat{c}_n^{\dagger}\hat{c}_n\Big].
\end{equation}
Here, $\hat{c}_{j}^{\dagger}$ ($\hat{c}_{j}$) creates (annihilates) a spinless fermion on the $j$-th site, $L$ is the total number of lattice sites, and $N$ is the maximum range of the hopping and pairing. The parameters $J_r$ denote the hopping and pairing amplitudes between sites separated by $r$ lattice spacings, and $\mathrm{h.c.}$ stands for the Hermitian conjugate. For finite $L$, $\hat H$ and $\hat H^\dagger$ are bounded operators defined on the entire $2^L$-dimensional fermionic Fock space. Eq.~\eqref{eq:Hgen} describes the conditional evolution under continuous monitoring of local occupations with jump operators $L_j=\sqrt{2\gamma}\,\hat n_j$. The monitoring protocol and the derivation of the effective Hamiltonian are detailed in Appendix~\ref{app:noclick}.

Using Fourier transformation $\hat{c}_n = \frac{1}{\sqrt{L}}\sum_k e^{ikn}\hat{c}_{k}$, the Hamiltonian is expressed in the Nambu basis $\hat{\Psi}_k = (\hat c_k,\hat c_{-k}^{\dagger})^T$ as $\hat{H} = \frac{1}{2}\sum_{k}\hat{\Psi}^{\dagger}_k H(k)\hat{\Psi}_k$, where
\begin{equation}
\begin{aligned}\label{eq:Hgenk}
&H(k) = h_y(k)\sigma_y + h_z(k)\sigma_z, \\
& h_y(k) = \sum_r J_r\sin(kr),\\
& h_z(k) = -i\gamma+\sum_r J_r\cos(kr).
\end{aligned}  
\end{equation}
Diagonalizing $H(k)$ gives the complex eigenvalues
\begin{equation}\label{eq:E}
\begin{aligned}
E_{\pm}(k) &= \pm\sqrt{h_y^2(k) + h_z^2(k)} \\
& =  \pm\sqrt{A_k +iB_k}\\
&= \pm (\Lambda_k+ i\Gamma_k).    
\end{aligned}
\end{equation}
The sign of the quasiparticle energy can be chosen independently for each momentum $k$. We adopt the convention $\Gamma_k \le 0$, so that the modes with vanishing decay rate $\Gamma_k = 0$ are those that survive at long times~\cite{Turkeshi2023}.

In what follows we focus on the case $N=2$ (coupling up to next-nearest neighbors), which is sufficient to illustrate the essential physics while remaining analytically tractable. We set $J_{1}=1$ as the energy unit. The real and imaginary parts of $E(k)$ are then
\begin{align}
&\Gamma_k=-\sqrt{\frac{\sqrt{A_k^2+B_k^2}-A_k}{2}},\\
&\Lambda_k=\frac{B_k}{2\Gamma_k}.\label{eq:Gk}
\end{align}
where $A_k = 1 + J_2^2 - \gamma^2 + 2J_2\cos k$, $ B_k = -2\gamma\big[\cos k + J_2\cos(2k)\big]$.

We focus on the imaginary part of the spectrum, which determines the dynamical steady state. Setting $\Gamma_k=0$ and using $\cos(2k)=2\cos^{2}k-1$, the condition reduces to the quadratic equation $2J_2\cos^{2}k+\cos k-J_2=0$, whose solutions are
\begin{equation}\label{Fermion_p}
	\cos(k_1) = \frac{-1 + \sqrt{1 + 8J_2^2}}{4J_2}, \quad \cos(k_2) = \frac{-1 - \sqrt{1 + 8J_2^2}}{4J_2}
\end{equation}
For $k$ to exist, $|\cos k|\le 1$ must hold. The root $k_{1}$ exists for all $J_2>0$, while $k_{2}$ requires $J_2>1$ to lie inside the Brillouin zone. Setting $A_k=0$ (i.e., $|h_y(k_\alpha)|=\gamma$) gives the dissipation thresholds at which the two pairs of Fermi points become ineffective
\begin{equation}\label{Eq:Cri_point}
\begin{aligned}
&\gamma_1 = \sqrt{ \frac{1}{2} + J_2^2 + \frac{1}{2}\sqrt{1 + 8J_2^2} },\\
&\gamma_2 = \sqrt{ \frac{1}{2} + J_2^2 - \frac{1}{2}\sqrt{1 + 8J_2^2} }
\end{aligned}
\end{equation}
As $\gamma$ increases past $\gamma_{2}$, the $k_{2}$ pair is the first to disappear, reducing the number of effective Fermi-point pairs from $2$ to $1$. Crossing $\gamma_{1}$ eliminates the $k_{1}$ pair and leaves no effective Fermi-point pairs.

In the next section we demonstrate, both numerically and analytically, that these two critical points dictate the entanglement phase transition.

\section{Entanglement Phase Transition}\label{Sec.3}
For a Gaussian initial state, the quadratic no-click dynamics preserve Gaussianity, allowing efficient numerical simulation using two-point correlation functions~\cite{Turkeshi2023}. We consider an initial state $\ket{\psi(0)}$ evolving under the non-Hermitian Hamiltonian $\hat{H}$. The normalized state at time $t$ is
\begin{equation}
\ket{\psi(t)} = \frac{e^{-i\hat{H}t}\ket{\psi(0)}}
{\lVert e^{-i\hat{H}t}\ket{\psi(0)}\rVert}.
\label{eq:psi_t}
\end{equation}
Since the system is non-interacting, the time-evolved state remains a pure Gaussian fermionic state at all times, and all correlation functions are fully determined by the single-particle correlation matrix $C(t)$~\cite{Peschel2003,PeschelEisler2009}. Due to translational invariance, $C(t)$ admits the Fourier representation
\begin{equation}
C_{mn}(t) = \frac{1}{L}\sum_{k} e^{ik(m-n)} C_k(t),
\label{eq:Cmn}
\end{equation}
where the $2\times 2$ symbol $C_k(t)$ is expressed through the Bloch vector $\vec{m}_k(t) = (m_{x,k}(t),\,m_{y,k}(t),\,m_{z,k}(t))$ of the time-evolved state $\ket{\psi_k(t)}$ as
\begin{equation}
\begin{aligned}
&C_k(t) = \frac{1}{2}\bigl[\mathbb{I} + \vec{m}_k(t)\cdot\vec{\sigma}\,\bigr],\\
&m_{\nu,k}(t) = \left\langle \psi_k(t) \right| \sigma_\nu \left| \psi_k(t) \right\rangle, 
\end{aligned}\label{eq:Ck}
\end{equation}
where $\nu=x,y,z$ and $\sigma_\nu$ are the Pauli matrices. The $k$-space states $\ket{\psi_k(t)}$ are obtained by evolving the initial spinor $\ket{\psi_k(0)} = \frac{1}{\sqrt{2}}(1,\,e^{ik/2})^{T}$ governed by the $2\times 2$ Hamiltonian $H(k)$. The specific form of the initial state affects only the transient dynamics. The steady-state properties, which are the focus of this work, are determined entirely by the eigenmodes with the slowest decay and are independent of the initial condition~\cite{Turkeshi2023}.
 \begin{figure}[tbp]
	\centering	
    \includegraphics[width=8.5cm]{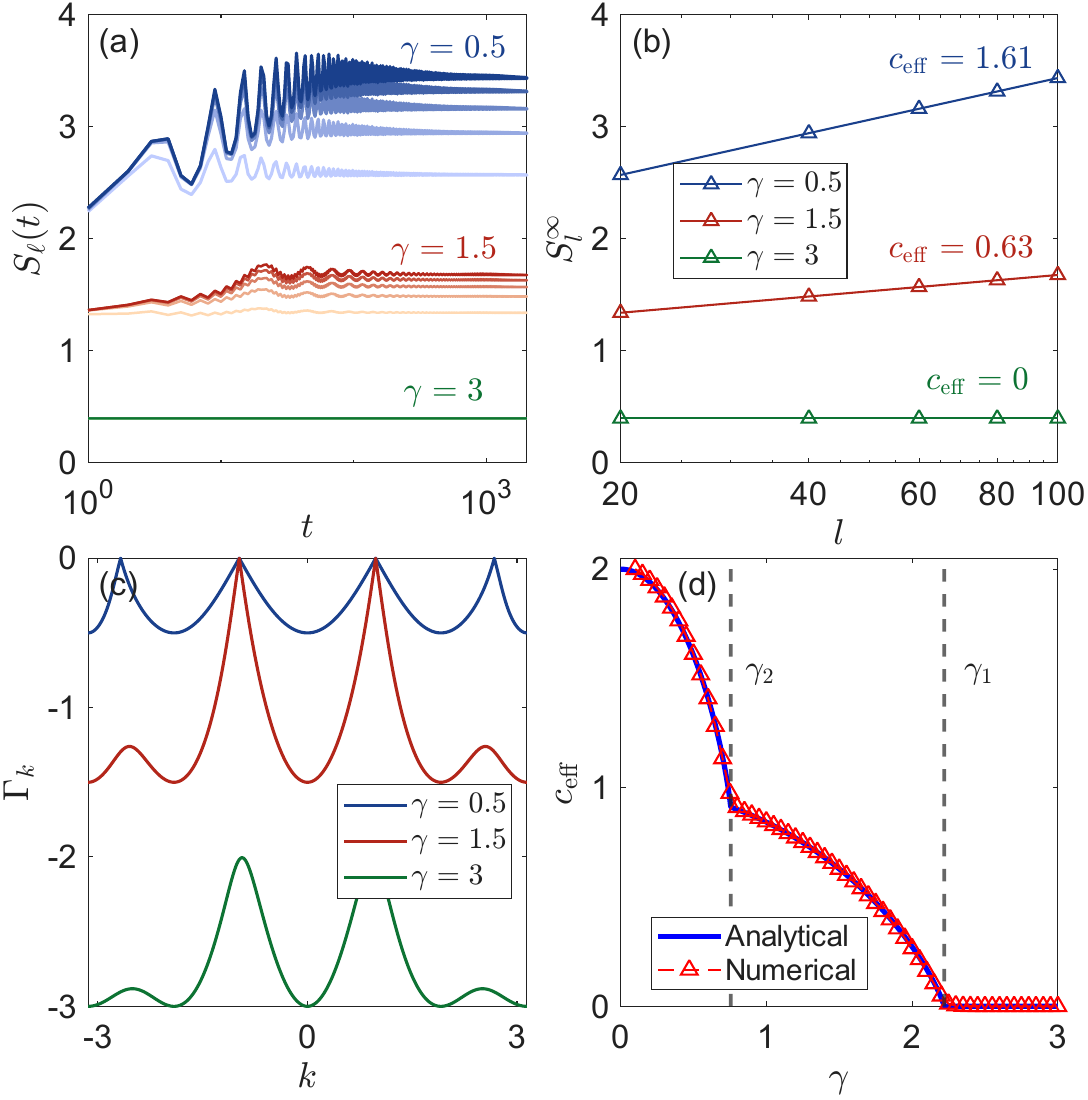}
	\caption{(a) Time evolution of the entanglement entropy $S_l(t)$ for $\gamma=0.5$, $\gamma=1.5$ and $\gamma=3$ at $l = 20, 40, 60, 80, 100$. (b) Steady-state entanglement entropy $S_l^{\infty}$ as a function of $l$ for $\gamma=0.5$, $1.5$, and $3$. (c) Imaginary spectrum $\Gamma_k$ for the same three values of $\gamma$. (d) Effective central charge $c_{\rm eff}$ as a function of $\gamma$, where the critical dissipation $\gamma_2=0.756$ and $\gamma_1=2.221$. The parameters are chosen as $L=10000$ and $J_2=1.5$. }\label{Fig_1}
\end{figure}

Partitioning the chain into a connected subsystem $A$ of $l$ consecutive sites and its complement $B$, the reduced correlation matrix of subsystem $A$ is $C^A_{mn}(t) = C_{mn}(t)$ for $m,n\in A$, with dimension $2l\times 2l$. Due to the Nambu particle-hole symmetry inherent in the BdG formalism, the $2l$ eigenvalues of $C^A(t)$ appear in $l$ pairs $(\zeta_j(t),\,1-\zeta_j(t))$. The von-Neumann entanglement entropy at time $t$ is then
\begin{equation}
S_l(t) = -\sum_{j=1}^{l}\Bigl[\,\zeta_j(t)\ln\zeta_j(t) + \bigl(1-\zeta_j(t)\bigr)\ln\bigl(1-\zeta_j(t)\bigr)\Bigr].
\label{eq:SEE}
\end{equation}

In Fig.~\ref{Fig_1}, we present the numerical results for $J_2 = 1.5$. One can observe that, at relatively low dissipation rates $\gamma$, $S_l(t)$ grows until it reaches a steady-state value, and this steady-state entanglement entropy increases as the subsystem size increases. However, at higher dissipation rates $\gamma$, $S_{l}(t)$ becomes independent of $l$, obeying an area law. In Fig.~\ref{Fig_1}(b), we extract the steady-state entanglement entropy $S_l^{\infty} = \frac{1}{T_2-T_1}\int_{T_1}^{T_2} S_l(t)\,dt$, with $[T_1,T_2]=[1800,2000]$ chosen well inside the stationary plateau. Fitting $S_l^{\infty} = \frac{c_{\rm eff}}{3}\ln l + \text{const}$~\cite{Calabrese2004,Turkeshi2023}, we obtain $c_{\rm eff}=1.61$ at $\gamma=0.5$, reflecting the contribution of two Fermi-point pairs. As $\gamma$ increases, $c_{\rm eff}$ decreases continuously, taking the values $0.63$ at $\gamma=1.5$ and zero at $\gamma=3$. signaling a dissipation-driven entanglement phase transition from a logarithmic-law to an area-law phase.

Due to the non-unitary evolution, the steady-state at long times is governed by the eigenmodes with the slowest decay. With the convention $\Gamma_k \le 0$ introduced in Sec.~\ref{Sec.2}, the steady state is governed by the eigenmodes at the Fermi points where $\Gamma_k = 0$. At these non-Hermitian Fermi points the decay rate $\Gamma_k$ vanishes and the branch of the spectrum that dominates the steady state switches, producing jump singularities in the steady-state correlation matrix~\cite{Turkeshi2023}.

For $J_2=1.5$, Eq.~(\ref{Eq:Cri_point}) gives the critical thresholds $\gamma_2\approx0.756$ and $\gamma_1\approx2.221$. The three values of $\gamma$ shown in Figs.~\ref{Fig_1}(a)(b) correspond to regimes with two, one, and zero pairs of Fermi points, as illustrated in Fig.~\ref{Fig_1}(c). In Appendix~\ref{app:FH} we prove, using the Fisher--Hartwig theorem~\cite{Jin2004,Basor2025}, that each pair of non-Hermitian Fermi points contributes an independent universal term to the effective central charge, leading to the closed-form expression~\cite{Turkeshi2023}
\begin{equation}\label{eq:ceff_simple}
  c_{\rm eff} = \sum_{\alpha=1}^{N_p}
    \mathcal{I}\!\left(\frac{\gamma}{|h_y(k_\alpha^*)|}\right),
\end{equation}
where $k_\alpha^*$ are the Fermi points and the universal scaling function $\mathcal{I}(\beta)$ is
\begin{equation}\label{eq:Ibeta_simple}
  \mathcal{I}(\beta) = \frac{12}{\pi^{2}}\,
      \operatorname{Re}\int_{0}^{1} d\lambda\;
      \frac{\Upsilon(\lambda)}{1-\lambda^{2}}\;
      \frac{\lambda\sqrt{1-\beta^{2}}}{\sqrt{\lambda^{2}-\beta^{2}}},
\end{equation}
with $\Upsilon(x) = -\frac{1+x}{2}\ln\frac{1+x}{2}- \frac{1-x}{2}\ln\frac{1-x}{2}$. Eq.~\eqref{eq:ceff_simple} shows that $c_{\rm eff}$ is determined by the number of surviving Fermi-point pairs $N_p$ and the local dispersion at those points. The analytical prediction agrees excellently with direct numerical simulation across the full range of $\gamma$, as shown in Fig.~\ref{Fig_1}(d). The derivative $dc_{\rm eff}/d\gamma$ exhibits a discontinuity each time a Fermi-point pair disappears at $\gamma_2$ or $\gamma_1$, confirming that $N_p$ is the fundamental quantity controlling the entanglement scaling.

Since the $N$-range Kitaev chain can host up to $N$ pairs of Fermi points ($N_p \le N$), increasing the coupling range $N$ in Eq.~\eqref{eq:Hgen} enriches the zero-crossing structure of the imaginary spectrum and thereby enlarges the maximal number of surviving Fermi-point pairs.  Physically, each additional harmonic $\cos(rk)$ in the dispersion can introduce new momenta at which the decay rate $\Gamma_k$ vanishes, creating extra long-lived quasiparticle channels. Each such channel carries an independent contribution to the steady-state entanglement, so that $c_{\rm eff}$ grows with the number of active Fermi-point pairs. Extending the coupling range thus provides a direct and practical means to tune the effective central charge. In Appendix~\ref{app:N4}, we briefly discuss the results for $N=4$.

\section{Relation between Winding Number and Fermi-Point Pairs}\label{Sec.4}
The slope discontinuities of $c_{\rm eff}(\gamma)$ suggest that the entanglement scaling is controlled by a quantity that changes in discrete steps, namely the number of Fermi-point pairs $N_p$. Ref.~\cite{Zhou2024} observed that, in the same model, the stepwise disappearance of Fermi-point pairs coincides with changes of the chiral winding number $w$, hinting at what appears to be a deep topological origin. Here, we show that each effective Fermi-point pair contributes either $+1$ or $-1$ to the winding number. Consequently, $|w|\le N_p$, with equality if and only if all contributions have the same sign. Contributions with opposite signs partially cancel, giving $|w|<N_p$. Although changes in the winding number coincide with the slope discontinuities of $c_{\rm eff}(\gamma)$, there is no quantitative correspondence between their variations.

For real couplings $J_r$, define
\begin{equation}
\begin{aligned}
X(k)&=\sum_{r=1}^{N}J_r\cos(rk),\\
q(k)&=h_z(k)+ih_y(k)=X(k)+i[h_y(k)-\gamma].
\end{aligned}
\label{eq:q_definition}
\end{equation}
The Hamiltonian in Eq.~\eqref{eq:Hgenk} satisfies $\sigma_x H(k)\sigma_x=-H(k)$, so the winding number can be calculated as
\begin{equation}
w=\frac{1}{2\pi i}\int_{-\pi}^{\pi}\frac{\partial_k q(k)}{q(k)}\,dk,
\label{eq:w}
\end{equation}
where increasing $k$ fixes the orientation of the contour. Throughout the following derivation, we assume $\gamma>0$, $q(k)\neq0$ throughout the Brillouin zone, and that the zeros of $X(k)$ in $(0,\pi)$ are simple.

Let $k_\alpha\in(0,\pi)$ denote the zeros of $X(k)$, with each root representing a candidate Fermi-point pair $\pm k_\alpha$. At these momenta, the squared quasiparticle energy reduces to
\begin{equation}
E^2(k_\alpha)=h_y^2(k_\alpha)-\gamma^2.
\end{equation}
A candidate pair is effective when $|h_y(k_\alpha)|>\gamma$, so that its quasiparticle energies are real and nonzero. We collect the indices of all effective pairs into the set $\mathcal{F}_\gamma$ and denote the number of such pairs by $N_p$
\begin{equation}
\mathcal{F}_\gamma=\{\alpha:|h_y(k_\alpha)|>\gamma\},
\qquad
N_p=|\mathcal{F}_\gamma|.
\label{eq:effective_pairs}
\end{equation}
Here, $|\mathcal{F}_\gamma|$ denotes the number of elements in the set. The threshold $|h_y(k_\alpha)|=\gamma$ corresponds to the coalescence of the two quasiparticle eigenvalues and eigenvectors at a zero-energy exceptional point and is excluded from the effective-pair count.

To evaluate $w$, we count the oriented intersections of the closed curve $q(k)$ with the positive imaginary axis. At such an intersection, $X(k)=0$ and $h_y(k)-\gamma>0$. The angular velocity of the curve is
\begin{equation}
\left.\partial_k\arg q(k)\right|_{X(k)=0}=-\frac{X'(k)}{h_y(k)-\gamma}.
\end{equation}
A transverse intersection therefore contributes $-\operatorname{sgn}X'(k)$ to the oriented crossing count. The winding number is consequently
\begin{equation}
w=-\sum_{\substack{k\in[-\pi,\pi)\\X(k)=0,\ h_y(k)>\gamma}}\operatorname{sgn}X'(k).
\label{eq:w_crossing_count}
\end{equation}
We now group the intersections into pairs $\pm k_\alpha$. Since $X(k)$ is even and $h_y(k)$ is odd,
\begin{equation}
\begin{aligned}
X'(-k_\alpha)&=-X'(k_\alpha),\\
h_y(-k_\alpha)&=-h_y(k_\alpha).  
\end{aligned}
\end{equation}
If $|h_y(k_\alpha)|<\gamma$, both members of the pair lie below the real axis in the $q$ plane and neither intersects the positive imaginary axis. If $|h_y(k_\alpha)|>\gamma$, exactly one member intersects that axis. The corresponding pair contribution to Eq.~\eqref{eq:w_crossing_count} is
\begin{equation}
w_\alpha=
\begin{cases}
-\operatorname{sgn}[X'(k_\alpha)h_y(k_\alpha)],
& |h_y(k_\alpha)|>\gamma,\\
0,
& |h_y(k_\alpha)|<\gamma.
\end{cases}
\label{eq:pair_contribution}
\end{equation}
Defining the orientation factor of an effective pair as
\begin{equation}
\eta_\alpha=-\operatorname{sgn}[X'(k_\alpha)h_y(k_\alpha)]\in\{-1,+1\},
\label{eq:orientation_factor}
\end{equation}
we obtain the exact signed-counting relation
\begin{equation}
w=\sum_{\alpha\in\mathcal{F}_\gamma}\eta_\alpha.
\label{eq:signed_counting}
\end{equation}
In contrast, $N_p$ counts the effective pairs without orientation-dependent signs. Hence,
\begin{equation}
|w|\le N_p.
\label{eq:w_bound}
\end{equation}
For $N_p>0$, equality holds if and only if all effective pairs have the same orientation factor. For $N_p=0$, both quantities vanish. The anticommutation symmetry alone does not enforce the common-orientation condition.

For the next-nearest-neighbor model in the main text, this condition can be established explicitly. Setting $J_1=1$ and $J_2>0$, we have
\begin{equation}
\begin{aligned}
X(k)&=\cos k+J_2\cos(2k),\\
h_y(k)&=\sin k+J_2\sin(2k).
\end{aligned}
\end{equation}
Introduce $R=\sqrt{1+8J_2^2}$ and label the roots by
\begin{equation}
\cos k_\pm=\frac{-1\pm R}{4J_2}.
\label{eq:range2_roots}
\end{equation}
The root $k_+$ lies in $(0,\pi)$ for all $J_2>0$, whereas $k_-$ lies in this interval only for $J_2>1$. At either existing root,
\begin{equation}
\begin{aligned}
X'(k_\pm)&=\mp R\sin k_\pm,\\
h_y(k_\pm)&=\frac{1\pm R}{2}\sin k_\pm.
\end{aligned}
\label{eq:range2_orientations}
\end{equation}
Since $R>1$ and $\sin k_\pm>0$, both roots satisfy $X'(k_\pm)h_y(k_\pm)<0$. Thus every effective pair has $\eta_\alpha=+1$, and
\begin{equation}
w=N_p
\label{eq:Np_eq_w}
\end{equation}
for this $N=2$ model away from the exceptional-point thresholds. This equality follows from the crossing orientations of the specified coupling profile.

\begin{figure}[tbp]
\centering
\includegraphics[width=8.5cm]{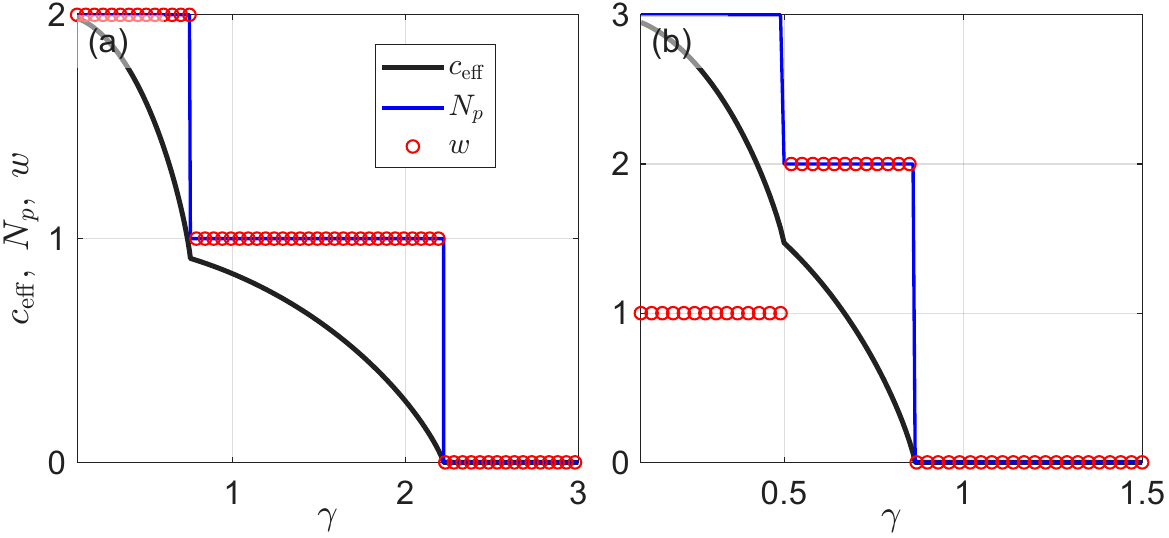}
\caption{Effective central charge $c_{\rm eff}$, number of effective Fermi-point pairs $N_p$, and winding number $w$ as functions of $\gamma$ for (a) $N=2$ with $J_1=1$, $J_2=1.5$, and (b) $N=3$ with $J_1=1$, $J_2=0$, $J_3=0.5$.}
\label{Fig_2}
\end{figure}

For $J_2=1.5$, the two positive-momentum roots are $k_1=k_+\simeq0.977$ and $k_2=k_-\simeq2.675$. Their pairing amplitudes are $h_y(k_1)\simeq2.22$ and $h_y(k_2)\simeq-0.755$. The corresponding thresholds are therefore $\gamma_1\simeq2.22$ and $\gamma_2\simeq0.755$. Both effective pairs have positive orientation factors, so their successive disappearance gives
\begin{equation}
w=N_p=
\begin{cases}
2, & 0<\gamma<\gamma_2,\\[3pt]
1, & \gamma_2<\gamma<\gamma_1,\\[3pt]
0, & \gamma>\gamma_1,
\end{cases}
\label{eq:w_evolution}
\end{equation}
in agreement with Fig.~\ref{Fig_2}(a).

At $\gamma=|h_y(k_\alpha)|$, either $q(k_\alpha)$ or $q(-k_\alpha)$ vanishes, and the winding number is undefined at the transition itself. As $\gamma$ increases through the threshold, the pair becomes inactive. For fixed couplings and an isolated threshold, its removal changes the winding number by $-\eta_\alpha$ and reduces $N_p$ by one. In the present $N=2$ model, $\eta_\alpha=+1$, so both quantities decrease by one. At the same threshold, the contribution $\mathcal{I}(\gamma/|h_y(k_\alpha)|)$ in Eq.~\eqref{eq:ceff_simple} vanishes continuously. The changes in $w$ and the nonanalytic behavior of $c_{\rm eff}$ therefore occur at the same thresholds for this coupling profile.

The equality $|w|=N_p$ need not hold at longer coupling ranges. As an explicit example, consider $J_1=1$, $J_2=0$, $J_3=1/2$, and $\gamma=1/4$. In this case,
\begin{equation}
X(k)=\cos k+\frac12\cos(3k)
=\frac12\cos k\left(4\cos^2k-1\right),
\end{equation}
whose three roots in $(0,\pi)$ are $\pi/3$, $\pi/2$, and $2\pi/3$. Their pairing amplitudes are, respectively, $\sqrt{3}/2$, $1/2$, and $\sqrt{3}/2$, so all three pairs are effective. However, Eq.~\eqref{eq:orientation_factor} gives the orientation factors $(+1,-1,+1)$. Thus, although $N_p=3$, the signed sum in Eq.~\eqref{eq:signed_counting} yields $w=1$. Figure~\ref{Fig_2}(b) shows the dependence on $\gamma$ for the same coupling profile. For $0<\gamma<1/2$, all three pairs are effective, giving $N_p=3$ and $w=1$. At $\gamma=1/2$, the pair at $k=\pi/2$, whose orientation factor is $-1$, becomes inactive. Consequently, $N_p$ decreases to 2, whereas $w$ increases to 2. Its contribution to $c_{\rm eff}$ is nevertheless positive and vanishes continuously at this threshold. The remaining two pairs disappear simultaneously at $\gamma=\sqrt{3}/2$, beyond which $N_p=w=c_{\rm eff}=0$. Thus, the winding number and the entanglement coefficient change at the same thresholds in this example, even though the winding number increases at the first threshold while the entanglement coefficient decreases.

Building on the connection between entanglement transitions and changes in the winding number observed in Ref.~\cite{Zhou2024}, our results clarify how the winding number and the entanglement coefficient arise from the same effective Fermi-point pairs. Figs.~\ref{Fig_2}(a) and \ref{Fig_2}(b) illustrate the distinction between their signed contributions to $w$ and their nonnegative contributions to $c_{\rm eff}$. In Fig.~\ref{Fig_2}(a), all effective pairs have positive orientation factors, giving $w=N_p$. In Fig.~\ref{Fig_2}(b), contributions with opposite signs partially cancel in $w$, whereas their contributions to $c_{\rm eff}$ remain nonnegative. According to Eq.~\eqref{eq:ceff_simple}, each entanglement contribution depends on the local ratio $\gamma/|h_y(k_\alpha)|$. The winding number alone therefore cannot determine the steady-state entanglement coefficient, which depends on both the number of effective pairs and the strengths of the corresponding discontinuities in the correlation-matrix symbol.

\section{Conclusion}\label{Sec.5}
In this work we have shown that, in the no-click limit, the steady-state entanglement scaling is governed by the non-Hermitian Fermi-point pairs of the effective non-Hermitian Hamiltonian. Using the Fisher--Hartwig theorem for block-Toeplitz correlation matrices, we demonstrated that each such pair contributes an independent universal term to the effective central charge, whose magnitude depends on the local dispersion at the Fermi point through the universal function $\mathcal{I}(\gamma/|h_y|)$. Physically, a larger number of Fermi-point pairs means more long-lived quasiparticles survive the non-unitary evolution, each carrying an independent contribution to the steady-state entanglement. The entanglement phase transition occurs through the successive disappearance of Fermi-point pairs as the dissipation strength increases. When all pairs are extinguished the steady-state entanglement entropy obeys an area law.

We further derived a signed-counting relation between the winding number and the effective Fermi-point pairs. The equality $|w|=N_p$ requires all effective pairs to have the same orientation factor, a condition satisfied by the next-nearest-neighbor model studied here. For a longer-range coupling profile, opposite orientation factors produce partial cancellation in the winding number. In this example, removing a negatively oriented pair increases $w$ while reducing both $N_p$ and $c_{\rm eff}$. The winding number alone therefore does not determine the entanglement coefficient, which depends on both the number of effective pairs and the local ratios $\gamma/|h_y(k_\alpha)|$.

\begin{acknowledgments}
This work was supported by the National Key Research and Development Program of China (Grant No. 2022YFA1405300), the Open Fund of Key Laboratory of Atomic and Subatomic Structure and Quantum Control (Ministry of Education) and the Guangdong Provincial Quantum Science Strategic Initiative (Grant No. GDZX2204003). We acknowledge the assistance provided by GPT-6.1 Sol (OpenAI) in deriving the winding number equation and revising this manuscript.
\end{acknowledgments}

\section*{DATA AVAILABILITY}
The data that support the findings of this article are not publicly available. The data are available from the authors upon reasonable request.
\appendix

\section{Derivation of the Non-Hermitian Hamiltonian}
\label{app:noclick}
Here, we use the quantum trajectory approach to derive the non-Hermitian Hamiltonian in Eq.~\eqref{eq:Hgen}. It describes the no-click evolution of the long-range Kitaev chain under continuous monitoring of local occupations. We set $\hbar=1$ and consider a finite chain with real couplings and periodic boundary conditions. The coherent dynamics are governed by
\begin{equation}
\hat H_0=\frac12\sum_{j=1}^{L}\sum_{r=1}^{N}J_r\left(\hat c_j^\dagger\hat c_{j+r}+\hat c_j\hat c_{j+r}+\mathrm{h.c.}\right).
\label{eq:monitor_H0}
\end{equation}
We continuously monitor the local occupations through a quantum-jump protocol with jump operators
\begin{equation}
L_j=\sqrt{2\gamma}\,\hat n_j,
\label{eq:monitor_L}
\end{equation}
where $\hat n_j=\hat c_j^\dagger\hat c_j$ and $\gamma>0$. The density matrix averaged over measurement records obeys the Lindblad equation~\cite{Lindblad1976,Gorini1976}
\begin{equation}
\frac{d\rho_{\rm av}}{dt}=-i[\hat H_0,\rho_{\rm av}]+\sum_j\left(L_j\rho_{\rm av}L_j^\dagger-\frac12\{L_j^\dagger L_j,\rho_{\rm av}\}\right).
\label{eq:monitor_master}
\end{equation}
In the no-click limit, we retain only trajectories with no detected clicks at any site throughout the evolution. The conditional dynamics are then generated by
\begin{equation}
\hat H_{\rm eff}=\hat H_0-\frac{i}{2}\sum_jL_j^\dagger L_j=\hat H_0-i\gamma\sum_j\hat n_j,
\label{eq:monitor_Heff}
\end{equation}
where we used $\hat n_j^2=\hat n_j$.

\section{Fisher--Hartwig derivation of $c_{\rm eff}$}\label{app:FH}
At a non-Hermitian Fermi point $k_\alpha^*$, the condition $\sum_r J_r\cos(k_\alpha^* r) = 0$ holds and the Hamiltonian reduces to
\begin{equation}\label{eq:H_Fermi}
  H(k_\alpha^*) = h_y(k_\alpha^*)\sigma_y - i\gamma\sigma_z.
\end{equation}
The normalized right eigenstates of this matrix, with eigenvalues $\pm E_\alpha$ and $E_\alpha=\sqrt{h_y^2(k_\alpha^*)-\gamma^2}>0$, have Bloch vectors $\vec{m}_{\pm}^{(\alpha)}=(m_x^{(\alpha)},\pm m_y^{(\alpha)},0)$, where
\begin{equation}\label{eq:Bloch_app}
  m_x^{(\alpha)} = -\frac{\gamma}{h_y(k_\alpha^*)},\qquad
  m_y^{(\alpha)} = \frac{\sqrt{h_y^{2}(k_\alpha^*) - \gamma^{2}}}{h_y(k_\alpha^*)}.
\end{equation}
Under normalized nonunitary evolution, the dominant right eigenmode is the one with the largest imaginary part of its eigenvalue, provided that the initial expansion coefficient with this mode is nonzero. To describe the branch exchange locally, choose an analytic eigenvalue $\varepsilon(k)$ satisfying $\varepsilon(k_\alpha^*)=E_\alpha$. Differentiating $\varepsilon^2=h_y^2+(X-i\gamma)^2$ gives $\partial_k\operatorname{Im}\varepsilon|_{k_\alpha^*} =-\gamma X'(k_\alpha^*)/E_\alpha\ne0$ for a simple effective Fermi point. The dominant eigenstate therefore switches across the Fermi point.

Consequently, the symbol $\Phi(k)\equiv C_k^\infty$ of the stationary correlation matrix has jump discontinuities at $k=\pm k_\alpha^*$. Its two one-sided limits at $k_\alpha^*$ are $\Phi_+^{(\alpha)}$ and $\Phi_-^{(\alpha)}$, in either order.
\begin{equation}\label{eq:Phi_Fermi}
  \Phi_{+}^{(\alpha)} = \frac{1}{2}\bigl(
      1 + m_x^{(\alpha)}\sigma_x + m_y^{(\alpha)}\sigma_y\bigr),
\end{equation}
and on the other side
\begin{equation}\label{eq:Phi_Fermi2}
  \Phi_{-}^{(\alpha)} = \frac{1}{2}\bigl(
      1 + m_x^{(\alpha)}\sigma_x - m_y^{(\alpha)}\sigma_y\bigr).
\end{equation}
Because $m_x^2 + m_y^2 = 1$, both symbols are rank-1 projectors. Writing $\Phi_{\pm}^{(\alpha)} = |\phi_{\pm}^{(\alpha)}\rangle\langle\phi_{\pm}^{(\alpha)}|$, their overlap is
\begin{equation}\label{eq:overlap}
  |\langle\phi_{+}^{(\alpha)}|\phi_{-}^{(\alpha)}\rangle|
  = |m_x^{(\alpha)}|
  = \frac{\gamma}{|h_y(k_\alpha^*)|}.
\end{equation}
The steady-state reduced correlation matrix $C_A^\infty$ for a contiguous subsystem of $l$ sites in the infinite chain is a $2l\times2l$ block Toeplitz matrix~\cite{Turkeshi2023,Rottoli2024}. Its symbol $\Phi(k)$ has jumps at the $N_p$ effective Fermi-point pairs. We consider distinct, simple effective Fermi points away from exceptional-point thresholds, so that the symbol is piecewise smooth.

Define
\begin{equation}
\begin{aligned}
&b_\alpha=\frac{\gamma}{|h_y(k_\alpha^*)|}\in(0,1),\\
&D_l(z)=\det(zI_{2l}-C_A^\infty),
\end{aligned}
\end{equation}
where $z\notin[0,1].$
The overlap in Eq.~\eqref{eq:overlap} specifies the local jump data. To obtain the determinant exponent, we introduce the jump matrix of the shifted symbol $zI_2-\Phi(k)$,
\begin{equation}
J_\alpha(z)=(zI_2-\Phi_+^{(\alpha)})^{-1}(zI_2-\Phi_-^{(\alpha)}).
\end{equation}
Using the projector identities and $\operatorname{tr}(\Phi_+^{(\alpha)} \Phi_-^{(\alpha)})=b_\alpha^2$, we find 
\begin{equation}
\begin{aligned}
&\det J_\alpha(z)=1,\\
&\operatorname{tr}J_\alpha(z)=2+\frac{1-b_\alpha^2}{z(z-1)}.
\end{aligned}
\end{equation}
Set $\lambda=2z-1$ and $s_\alpha=\sqrt{1-b_\alpha^2}$. The two eigenvalues of $J_\alpha(z)$ are $\rho_\alpha(\lambda)$ and $\rho_\alpha^{-1}(\lambda)$, where
\begin{equation}
\rho_\alpha(\lambda)=\frac{\sqrt{\lambda^2-b_\alpha^2}+s_\alpha}     {\sqrt{\lambda^2-b_\alpha^2}-s_\alpha}.
\end{equation}
The square root is chosen to behave as $\lambda$ at infinity. With the principal matrix logarithm, define
\begin{equation}
B_\alpha(z)=\frac{1}{2\pi i}\log J_\alpha(z).
\end{equation}
It follows that
\begin{equation}
-\operatorname{tr}B_\alpha(z)^2=\frac{\log^2\rho_\alpha(2z-1)}{2\pi^2},
\end{equation}
where $\log\rho_\alpha$ tends to zero at infinity. Reversing the order of the one-sided limits replaces $J_\alpha$ by its inverse and leaves this expression unchanged.

The block Toeplitz determinant theorem gives a logarithmic exponent equal to the sum of $-\operatorname{tr}B_j^2$ over all jumps~\cite{Basor2025}. The required invertibility conditions hold for the present projector symbol when $z\notin[0,1]$. Indeed, writing $T=T[\Phi]$ for the semi-infinite Toeplitz operator, we have $0\le T\le I$ and
\begin{equation}
\begin{aligned}
&T[zI_2-\Phi]=zI-T,\\
&T[(zI_2-\Phi)^{-1}]=\frac{(z-1)I+T}{z(z-1)}.     
\end{aligned}
\end{equation}
Both operators are invertible, and the jump logarithms satisfy the principal-branch restriction of the theorem.

Since $\det[zI_2-\Phi(k)]=z(z-1)$ almost everywhere, and the jumps at $\pm k_\alpha^*$ have the same $b_\alpha$, the determinant asymptotics becomes
\begin{equation}
\log D_l(z)=l\log[z(z-1)]+\frac{\log l}{\pi^2}\sum_{\alpha=1}^{N_p}\log^2\rho_\alpha(2z-1)+O_z(1).
\end{equation}
Here $\alpha$ enumerates only the effective Fermi-point pairs. The logarithmic coefficient is therefore additive even when the projectors associated with different jumps do not commute.

Following the entropy contour prescription~\cite{Turkeshi2023}, introduce $h(z)=-z\ln z-(1-z)\ln(1-z)$ and write
\begin{equation}
S_l^\infty=\frac{1}{4\pi i}\oint_{\mathcal C}h(z)\partial_z\log D_l(z)\,dz,
\end{equation}
with the usual endpoint regularization understood. The contour is counterclockwise around $[0,1]$. The prefactor includes the factor $1/2$ removing Nambu double counting. The extensive determinant term does not contribute because $h(0)=h(1)=0$.

Writing $\Upsilon(\lambda)=h((1+\lambda)/2)$, the contribution of one effective Fermi-point pair to the coefficient of $\ln l$ is
\begin{equation}
a_\alpha=\frac{1}{4\pi^3 i}\oint_{\widehat{\mathcal C}}\Upsilon(\lambda)\partial_\lambda\log^2\rho_\alpha(\lambda)\,d\lambda,
\end{equation}
where $\widehat{\mathcal C}$ encloses $[-1,1]$. For $b_\alpha<\lambda<1$, define 
\begin{equation}
L_\alpha(\lambda)=\ln\frac{s_\alpha+\sqrt{\lambda^2-b_\alpha^2}}{s_\alpha-\sqrt{\lambda^2-b_\alpha^2}}.
\end{equation}
The boundary values satisfy $\log\rho_\alpha(\lambda\pm i0)=L_\alpha(\lambda)\mp i\pi$. Thus, the lower value of $\log^2\rho_\alpha$ minus its upper value is $4\pi iL_\alpha$. There is no discontinuity of $\log^2\rho_\alpha$ on $(-b_\alpha,b_\alpha)$, while the intervals $(-1,-b_\alpha)$ and $(b_\alpha,1)$ contribute equally.

Using
\begin{equation}
L_\alpha'(\lambda)=\frac{2\lambda\sqrt{1-b_\alpha^2}}{(1-\lambda^2)\sqrt{\lambda^2-b_\alpha^2}},
\end{equation}
the contour integral reduces to
\begin{equation}
a_\alpha=\frac{4}{\pi^2}\int_{b_\alpha}^{1}\Upsilon(\lambda)\frac{\lambda\sqrt{1-b_\alpha^2}}{(1-\lambda^2)\sqrt{\lambda^2-b_\alpha^2}}\,d\lambda=\frac{\mathcal I(b_\alpha)}{3}.
\end{equation}
This is the single-pair scaling function of Ref.~\cite{Turkeshi2023}. It is equivalent to the real-part integral over $[0,1]$ in the main text, since the integrand on $(0,b_\alpha)$ is purely imaginary.

Summing the logarithmic contributions from all effective pairs gives
\begin{equation}\label{eq:ceff_FH}
c_{\rm eff}=\sum_{\alpha=1}^{N_p}\mathcal I(b_\alpha)=\sum_{\alpha=1}^{N_p}\mathcal I\!\left(\frac{\gamma}{|h_y(k_\alpha^*)|}\right).
\end{equation}
Using the stationary logarithmic scaling form~\cite{Turkeshi2023}, we obtain
\begin{equation}\label{eq:S_FH}
S_l^\infty=\frac{c_{\rm eff}}{3}\ln l+\mathcal O(1).
\end{equation}
The coefficient depends on both the number of effective Fermi-point pairs and their local ratios $\gamma/|h_y(k_\alpha^*)|$.

\section{Case of $N=4$}\label{app:N4}
\begin{figure}[htbp]
	\centering	
    \includegraphics[width=8.5cm]{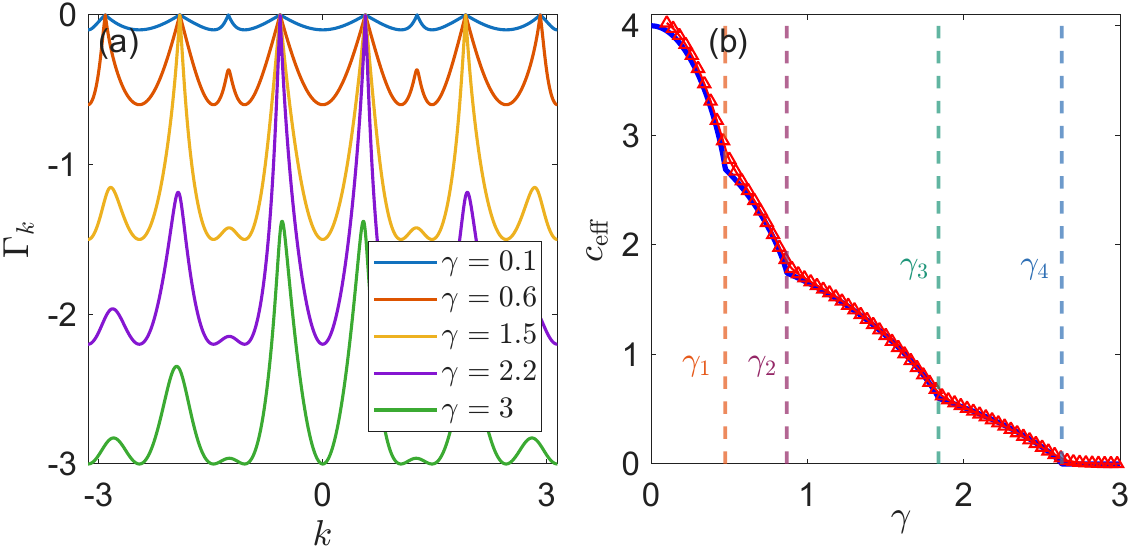}
	\caption{(a) Imaginary spectrum $\Gamma_k$ for the same three values of $\gamma$. (b) Effective central charge $c_{\rm eff}$ as a function of $\gamma$, where the critical dissipation $\gamma_1,\dots,\gamma_4 \approx 0.474,\,0.868,\,1.838,\,2.626$. The parameters are chosen as $J_1=1$, $J_2=0.5$, $J_3=0.5$, $J_4=1.5$ and $L=10000$.}\label{Fig_3}
\end{figure}

In this appendix, we briefly discuss the case $N=4$ to illustrate that extending the coupling range further enlarges the accessible effective central charge. For $N=4$, the Fermi-point pairs are determined by the condition $\sum_{r=1}^{4} J_r\cos(rk)=0$, from which four critical dissipation thresholds are obtained, $\gamma_1,\dots,\gamma_4 \approx 0.474,\,0.868,\,1.838,\,2.626$. Fig.~\ref{Fig_3}(a) shows the imaginary part of the spectrum for different intervals of $\gamma$. As $\gamma$ increases, the number of Fermi-point pairs decreases stepwise until the imaginary gap opens completely and the system enters the gapped phase. Fig.~\ref{Fig_3}(b) compares the effective central charge obtained numerically with the analytical prediction of Eq.~(\ref{eq:ceff_simple}). The two are in excellent agreement, and $dc_{\rm eff}/d\gamma$ exhibits a slope discontinuity at each critical threshold where a Fermi-point pair disappears.

\bibliography{references}

@article{GVidal2003,
  title = {Entanglement in Quantum Critical Phenomena},
  author = {Vidal, G. and Latorre, J. I. and Rico, E. and Kitaev, A.},
  journal = {Phys. Rev. Lett.},
  volume = {90},
  issue = {22},
  pages = {227902},
  numpages = {4},
  year = {2003},
  month = {Jun},
  publisher = {American Physical Society},
  doi = {10.1103/PhysRevLett.90.227902},
  url = {https://link.aps.org/doi/10.1103/PhysRevLett.90.227902}
}

@article{Amico2008,
  title = {Entanglement in many-body systems},
  author = {Amico, Luigi and Fazio, Rosario and Osterloh, Andreas and Vedral, Vlatko},
  journal = {Rev. Mod. Phys.},
  volume = {80},
  issue = {2},
  pages = {517--576},
  numpages = {0},
  year = {2008},
  month = {May},
  publisher = {American Physical Society},
  doi = {10.1103/RevModPhys.80.517},
  url = {https://link.aps.org/doi/10.1103/RevModPhys.80.517}
}

@article{Calabrese2004,
doi = {10.1088/1742-5468/2004/06/P06002},
url = {https://doi.org/10.1088/1742-5468/2004/06/P06002},
year = {2004},
month = {jun},
publisher = {},
volume = {2004},
number = {06},
pages = {P06002},
author = {Pasquale Calabrese and John Cardy},
title = {Entanglement entropy and quantum field theory},
journal = {Journal of Statistical Mechanics: Theory and Experiment}
}

@article{KAlexei2006,
  title = {Topological Entanglement Entropy},
  author = {Kitaev, Alexei and Preskill, John},
  journal = {Phys. Rev. Lett.},
  volume = {96},
  issue = {11},
  pages = {110404},
  numpages = {4},
  year = {2006},
  month = {Mar},
  publisher = {American Physical Society},
  doi = {10.1103/PhysRevLett.96.110404},
  url = {https://link.aps.org/doi/10.1103/PhysRevLett.96.110404}
}

@article{LMichael2006,
  title = {Detecting Topological Order in a Ground State Wave Function},
  author = {Levin, Michael and Wen, Xiao-Gang},
  journal = {Phys. Rev. Lett.},
  volume = {96},
  issue = {11},
  pages = {110405},
  numpages = {4},
  year = {2006},
  month = {Mar},
  publisher = {American Physical Society},
  doi = {10.1103/PhysRevLett.96.110405},
  url = {https://link.aps.org/doi/10.1103/PhysRevLett.96.110405}
}

@article{Nandkishore2015,
  title = {Many-Body Localization and Thermalization in Quantum Statistical Mechanics},
  author = {Nandkishore, Rahul and Huse, David A.},
  journal = {Annu. Rev. Condens. Matter Phys.},
  volume = {6},
  pages = {15},
  year = {2015},
  doi = {10.1146/annurev-conmatphys-031214-014726}
}

@article{Abanin2019,
  title = {Colloquium: Many-Body Localization, Thermalization, and Entanglement},
  author = {Abanin, Dmitry A. and Altman, Ehud and Bloch, Immanuel and Serbyn, Maksym},
  journal = {Rev. Mod. Phys.},
  volume = {91},
  pages = {021001},
  year = {2019},
  doi = {10.1103/RevModPhys.91.021001}
}

@article{Horodecki2009,
  title = {Quantum Entanglement},
  author = {Horodecki, Ryszard and Horodecki, Pawe{\l} and Horodecki, Micha{\l} and Horodecki, Karol},
  journal = {Rev. Mod. Phys.},
  volume = {81},
  pages = {865},
  year = {2009},
  doi = {10.1103/RevModPhys.81.865}
}

@article{Pezze2018,
  title = {Quantum Metrology with Nonclassical States of Atomic Ensembles},
  author = {Pezz{\`e}, Luca and Smerzi, Augusto and Oberthaler, Markus K. and Schmied, Roman and Treutlein, Philipp},
  journal = {Rev. Mod. Phys.},
  volume = {90},
  pages = {035005},
  year = {2018},
  doi = {10.1103/RevModPhys.90.035005}
}

@article{Alba2017,
  title = {Entanglement and Thermodynamics after a Quantum Quench in Integrable Systems},
  author = {Alba, Vincenzo and Calabrese, Pasquale},
  journal = {Proc. Natl. Acad. Sci. U.S.A.},
  volume = {114},
  pages = {7947},
  year = {2017},
  doi = {10.1073/pnas.1703516114}
}

@article{Cao2019,
  title   = {Entanglement in a fermion chain under continuous monitoring},
  author  = {Cao, Xiangyu and Tilloy, Antoine and De Luca, Andrea},
  journal = {SciPost Phys.},
  volume  = {7},
  number  = {2},
  pages   = {024},
  year    = {2019},
  doi     = {10.21468/SciPostPhys.7.2.024}
}

@article{Li2018,
  title   = {Quantum {Z}eno effect and the many-body entanglement transition},
  author  = {Li, Yaodong and Chen, Xiao and Fisher, Matthew P. A.},
  journal = {Phys. Rev. B},
  volume  = {98},
  number  = {20},
  pages   = {205136},
  year    = {2018},
  doi     = {10.1103/PhysRevB.98.205136}
}

@article{Li2019,
  title   = {Measurement-driven entanglement transition in hybrid quantum circuits},
  author  = {Li, Yaodong and Chen, Xiao and Fisher, Matthew P. A.},
  journal = {Phys. Rev. B},
  volume  = {100},
  number  = {13},
  pages   = {134306},
  year    = {2019},
  doi     = {10.1103/PhysRevB.100.134306}
}

@article{Chan2019,
  title   = {Unitary-projective entanglement dynamics},
  author  = {Chan, Amos and Nandkishore, Rahul M. and Pretko, Michael and Smith, Graeme},
  journal = {Phys. Rev. B},
  volume  = {99},
  number  = {22},
  pages   = {224307},
  year    = {2019},
  doi     = {10.1103/PhysRevB.99.224307}
}

@article{Turkeshi2021,
  title = {Measurement-induced entanglement transitions in the quantum Ising chain: From infinite to zero clicks},
  author = {Turkeshi, Xhek and Biella, Alberto and Fazio, Rosario and Dalmonte, Marcello and Schir{\'o}, Marco},
  journal = {Phys. Rev. B},
  volume = {103},
  issue = {22},
  pages = {224210},
  numpages = {13},
  year = {2021},
  month = {Jun},
  publisher = {American Physical Society},
  doi = {10.1103/PhysRevB.103.224210},
  url = {https://link.aps.org/doi/10.1103/PhysRevB.103.224210}
}

@article{Zhou2024,
  title   = {Entanglement phase transitions in non-{H}ermitian {K}itaev chains},
  author  = {Zhou, Longwen},
  journal = {Entropy},
  volume  = {26},
  number  = {3},
  pages   = {272},
  year    = {2024},
  doi     = {10.3390/e26030272}
}

@article{Fava2023,
  title   = {Nonlinear sigma models for monitored dynamics of free fermions},
  author  = {Fava, Michele and Piroli, Lorenzo and Swann, Tobias and Bernard, Denis and Nahum, Adam},
  journal = {Phys. Rev. X},
  volume  = {13},
  number  = {4},
  pages   = {041045},
  year    = {2023},
  doi     = {10.1103/PhysRevX.13.041045}
}

@article{Fava2024,
  title={Monitored Fermions with Conserved $U(1)$ Charge},
  author={Fava, Michele and Piroli, Lorenzo and Bernard, Denis and Nahum, Adam},
  journal={Phys. Rev. Research}, volume={6}, pages={043246}, year={2024},
  doi={10.1103/PhysRevResearch.6.043246}}

@article{Poboiko2023,
  title   = {Theory of free fermions under random projective measurements},
  author  = {Poboiko, Igor and P{\"o}pperl, Paul and Gornyi, Igor V. and Mirlin, Alexander D.},
  journal = {Phys. Rev. X},
  volume  = {13},
  number  = {4},
  pages   = {041046},
  year    = {2023},
  doi     = {10.1103/PhysRevX.13.041046}
}

@article{Kawabata2023,
  title   = {Entanglement phase transition induced by the non-{H}ermitian skin effect},
  author  = {Kawabata, Kohei and Numasawa, Tokiro and Ryu, Shinsei},
  journal = {Phys. Rev. X},
  volume  = {13},
  number  = {2},
  pages   = {021007},
  year    = {2023},
  doi     = {10.1103/PhysRevX.13.021007}
}

@article{Calabrese2005,
  title   = {Evolution of entanglement entropy in one-dimensional systems},
  author  = {Calabrese, Pasquale and Cardy, John},
  journal = {J. Stat. Mech.},
  volume  = {2005},
  number  = {04},
  pages   = {P04010},
  year    = {2005},
  doi     = {10.1088/1742-5468/2005/04/P04010}
}

@article{Basor2025,
  author = {Basor, Estelle and Ehrhardt, Torsten and Virtanen, Jani A.},
  title = {Asymptotics of block {Toeplitz} determinants with piecewise continuous symbols},
  journal = {Communications on Pure and Applied Mathematics},
  volume = {78},
  number = {1},
  pages = {120--160},
  year = {2025},
  doi = {10.1002/cpa.22223},
  eprint = {2307.00825},
  archivePrefix = {arXiv},
  primaryClass = {math.FA}
}

@article{Choi2020,
  title={Quantum Error Correction in Scrambling Dynamics and Measurement-Induced Phase Transition},
  author={Choi, Soonwon and Bao, Yimu and Qi, Xiao-Liang and Altman, Ehud},
  journal={Phys. Rev. Lett.}, volume={125}, pages={030505}, year={2020},
  doi={10.1103/PhysRevLett.125.030505}}

@article{Bao2020,
  title={Theory of the Phase Transition in Random Unitary Circuits with Measurements},
  author={Bao, Yimu and Choi, Soonwon and Altman, Ehud},
  journal={Phys. Rev. B}, volume={101}, pages={104301}, year={2020},
  doi={10.1103/PhysRevB.101.104301}}

@article{Gullans2020,
  title={Dynamical Purification Phase Transition Induced by Quantum Measurements},
  author={Gullans, Michael J. and Huse, David A.},
  journal={Phys. Rev. X}, volume={10}, pages={041020}, year={2020},
  doi={10.1103/PhysRevX.10.041020}}

@article{Jian2020,
  title={Measurement-Induced Criticality in Random Quantum Circuits},
  author={Jian, Chao-Ming and You, Yi-Zhuang and Vasseur, Romain and Ludwig, Andreas W. W.},
  journal={Phys. Rev. B}, volume={101}, pages={104302}, year={2020},
  doi={10.1103/PhysRevB.101.104302}}

@article{Fisher2023,
  title={Random Quantum Circuits},
  author={Fisher, Matthew P. A. and Khemani, Vedika and Nahum, Adam and Vijay, Sagar},
  journal={Annu. Rev. Condens. Matter Phys.}, volume={14}, pages={335}, year={2023},
  doi={10.1146/annurev-conmatphys-031720-030658}}

@Inbook{Potter2022,
author="Potter, Andrew C.
and Vasseur, Romain",
editor="Bayat, Abolfazl
and Bose, Sougato
and Johannesson, Henrik",
title="Entanglement Dynamics in Hybrid Quantum Circuits",
bookTitle="Entanglement in Spin Chains: From Theory to Quantum Technology Applications",
year="2022",
publisher="Springer International Publishing",
address="Cham",
pages="211--249",
isbn="978-3-031-03998-0",
doi="10.1007/978-3-031-03998-0_9",
url="https://doi.org/10.1007/978-3-031-03998-0_9"
}

@article{Alberton2021,
  title={Entanglement Transition in a Monitored Free-Fermion Chain: From Extended Criticality to Area Law},
  author={Alberton, O. and Buchhold, M. and Diehl, S.},
  journal={Phys. Rev. Lett.}, volume={126}, pages={170602}, year={2021},
  doi={10.1103/PhysRevLett.126.170602}}

@article{Buchhold2021,
  title={Effective Theory for the Measurement-Induced Phase Transition of Dirac Fermions},
  author={Buchhold, M. and Minoguchi, Y. and Altland, A. and Diehl, S.},
  journal={Phys. Rev. X}, volume={11}, pages={041004}, year={2021},
  doi={10.1103/PhysRevX.11.041004}}

@article{Muller2022,
  title={Measurement-Induced Dark State Phase Transitions in Long-Ranged Fermion Systems},
  author={M{\"u}ller, T. and Diehl, S. and Buchhold, M.},
  journal={Phys. Rev. Lett.}, volume={128}, pages={010605}, year={2022},
  doi={10.1103/PhysRevLett.128.010605}}

@article{Fleckenstein2022,
  title={Non-Hermitian Topology in Monitored Quantum Circuits},
  author={Fleckenstein, C. and Zorzato, A. and Varjas, D. and Bergholtz, E. J. and Bardarson, J. H. and Tiwari, A.},
  journal={Phys. Rev. Research}, volume={4}, pages={L032026}, year={2022},
  doi={10.1103/PhysRevResearch.4.L032026}}

@article{Biella2021,
  title={Many-Body Quantum Zeno Effect and Measurement-Induced Subradiance Transition},
  author={Biella, Alberto and Schir{\'o}, Marco},
  journal={Quantum}, volume={5}, pages={528}, year={2021},
  doi={10.22331/q-2021-08-19-528}}

@article{Turkeshi2023,
  title={Entanglement and Correlation Spreading in Non-Hermitian Spin Chains},
  author={Turkeshi, Xhek and Schir{\'o}, Marco},
  journal={Phys. Rev. B}, volume={107}, pages={L020403}, year={2023},
  doi={10.1103/PhysRevB.107.L020403}}

@article{LeGal2023,
  title={Volume-to-Area Law Entanglement Transition in a Non-Hermitian Free Fermionic Chain},
  author={Le Gal, Youenn and Turkeshi, Xhek and Schir{\'o}, Marco},
  journal={SciPost Phys.}, volume={14}, pages={138}, year={2023},
  doi={10.21468/SciPostPhys.14.5.138}}

@article{Skinner2019,
  title={Measurement-Induced Phase Transitions in the Dynamics of Entanglement},
  author={Skinner, Brian and Ruhman, Jonathan and Nahum, Adam},
  journal={Phys. Rev. X}, volume={9}, pages={031009}, year={2019},
  doi={10.1103/PhysRevX.9.031009}}

@misc{Wang2023,
      title={Measurement-induced integer families of critical dynamical scaling in quantum many-body systems}, 
      author={Zuo Wang and Shi-Liang Zhu and Li-Jun Lang and Liang He},
      year={2023},
      eprint={2308.06567},
      archivePrefix={arXiv},
      primaryClass={cond-mat.quant-gas},
      url={https://arxiv.org/abs/2308.06567}, 
}

@article{Lindblad1976,
  author  = {Lindblad, G.},
  title   = {On the generators of quantum dynamical semigroups},
  journal = {Communications in Mathematical Physics},
  volume  = {48},
  number  = {2},
  pages   = {119--130},
  year    = {1976},
  doi     = {10.1007/BF01608499}
}

@article{Gorini1976,
  author  = {Gorini, V. and Kossakowski, A. and Sudarshan, E. C. G.},
  title   = {Completely positive dynamical semigroups of {N}-level systems},
  journal = {Journal of Mathematical Physics},
  volume  = {17},
  number  = {5},
  pages   = {821--825},
  year    = {1976},
  doi     = {10.1063/1.522979}
}

@article{Rottoli2024,
doi = {10.1088/1742-5468/ad4860},
url = {https://doi.org/10.1088/1742-5468/ad4860},
year = {2024},
month = {jun},
publisher = {IOP Publishing},
volume = {2024},
number = {6},
pages = {063102},
author = {Rottoli, Federico and Fossati, Michele and Calabrese, Pasquale},
title = {Entanglement Hamiltonian in the non-Hermitian SSH model},
journal = {Journal of Statistical Mechanics: Theory and Experiment}
}

@article{Kitaev2001,
  title={Unpaired Majorana Fermions in Quantum Wires},
  author={Kitaev, A. Yu.},
  journal={Phys.-Usp.},
  volume={44},
  pages={131},
  year={2001},
  doi={10.1070/1063-7869/44/10S/S29}
}

@article{Peschel2003,
  title={Calculation of Reduced Density Matrices from Correlation Functions},
  author={Peschel, Ingo},
  journal={J. Phys. A: Math. Gen.},
  volume={36},
  pages={L205},
  year={2003},
  doi={10.1088/0305-4470/36/14/101}
}

@article{PeschelEisler2009,
  title={Reduced Density Matrices and Entanglement Entropy in Free Lattice Models},
  author={Peschel, Ingo and Eisler, Viktor},
  journal={J. Phys. A: Math. Theor.},
  volume={42},
  pages={504003},
  year={2009},
  doi={10.1088/1751-8113/42/50/504003}
}

@article{Jin2004,
  title={Quantum Spin Chain, Toeplitz Determinants and the Fisher--Hartwig Conjecture},
  author={Jin, B.-Q. and Korepin, V. E.},
  journal={J. Stat. Phys.},
  volume={116},
  pages={79},
  year={2004},
  doi={10.1023/B:JOSS.0000037230.37166.42}
}

@article{Ippoliti2021,
  title = {Entanglement Phase Transitions in Measurement-Only Dynamics},
  author = {Ippoliti, Matteo and Gullans, Michael J. and Gopalakrishnan, Sarang and Huse, David A. and Khemani, Vedika},
  journal = {Phys. Rev. X},
  volume = {11},
  issue = {1},
  pages = {011030},
  numpages = {23},
  year = {2021},
  month = {Feb},
  publisher = {American Physical Society},
  doi = {10.1103/PhysRevX.11.011030},
  url = {https://link.aps.org/doi/10.1103/PhysRevX.11.011030}
}

@article{Nahum2021,
  title = {Measurement and Entanglement Phase Transitions in All-To-All Quantum Circuits, on Quantum Trees, and in Landau-Ginsburg Theory},
  author = {Nahum, Adam and Roy, Sthitadhi and Skinner, Brian and Ruhman, Jonathan},
  journal = {PRX Quantum},
  volume = {2},
  issue = {1},
  pages = {010352},
  numpages = {70},
  year = {2021},
  month = {Mar},
  publisher = {American Physical Society},
  doi = {10.1103/PRXQuantum.2.010352},
  url = {https://link.aps.org/doi/10.1103/PRXQuantum.2.010352}
}

@article{Koh2023,
  title   = {Measurement-induced entanglement phase transition on a superconducting quantum processor with mid-circuit readout},
  author  = {Koh, Jin Ming and Sun, Shi-Ning and Motta, Mario and Minnich, Austin J.},
  journal = {Nat. Phys.},
  volume  = {19},
  pages   = {1314--1319},
  year    = {2023},
  doi     = {10.1038/s41567-023-02076-6}
}

@article{Szyniszewski2020,
  title = {Universality of Entanglement Transitions from Stroboscopic to Continuous Measurements},
  author = {Szyniszewski, M. and Romito, A. and Schomerus, H.},
  journal = {Phys. Rev. Lett.},
  volume = {125},
  issue = {21},
  pages = {210602},
  numpages = {6},
  year = {2020},
  month = {Nov},
  publisher = {American Physical Society},
  doi = {10.1103/PhysRevLett.125.210602},
  url = {https://link.aps.org/doi/10.1103/PhysRevLett.125.210602}
}

@article{Turkeshi2020,
  title = {Measurement-induced criticality in $(2+1)$-dimensional hybrid quantum circuits},
  author = {Turkeshi, Xhek and Fazio, Rosario and Dalmonte, Marcello},
  journal = {Phys. Rev. B},
  volume = {102},
  issue = {1},
  pages = {014315},
  numpages = {9},
  year = {2020},
  month = {Jul},
  publisher = {American Physical Society},
  doi = {10.1103/PhysRevB.102.014315},
  url = {https://link.aps.org/doi/10.1103/PhysRevB.102.014315}
}

@article{Herviou2019,
  author = {Herviou, Lo{\"i}c and Regnault, Nicolas and Bardarson, Jens H.},
  title = {Entanglement spectrum and symmetries in non-{Hermitian} fermionic non-interacting models},
  journal = {SciPost Phys.},
  volume = {7},
  pages = {069},
  year = {2019},
  doi = {10.21468/SciPostPhys.7.5.069}
}

@article{Chen2021,
	title = {Entanglement, non-hermiticity, and duality},
	pages = {003},
	author = {Chen, Li-Mei and Chen, Shuai A. and Ye, Peng},
	journal = {SciPost Phys.},
	volume = {11},
	year = {2021},
	publisher = {SciPost},
	doi = {10.21468/SciPostPhys.11.1.003},
	url = {https://scipost.org/10.21468/SciPostPhys.11.1.003}
}

@article{Chen2022,
  title = {Quantum entanglement of non-Hermitian quasicrystals},
  author = {Chen, Li-Mei and Zhou, Yao and Chen, Shuai A. and Ye, Peng},
  journal = {Phys. Rev. B},
  volume = {105},
  issue = {12},
  pages = {L121115},
  numpages = {6},
  year = {2022},
  month = {Mar},
  publisher = {American Physical Society},
  doi = {10.1103/PhysRevB.105.L121115},
  url = {https://link.aps.org/doi/10.1103/PhysRevB.105.L121115}
}

@article{Chen2024,
doi = {10.1088/0256-307X/41/12/127302},
url = {https://doi.org/10.1088/0256-307X/41/12/127302},
year = {2024},
month = {dec},
publisher = {Chinese Physical Society and IOP Publishing Ltd},
volume = {41},
number = {12},
pages = {127302},
author = {Chen, Li-Mei and Zhou, Yao and Chen, Shuai A. and Ye, Peng},
title = {Quantum Entanglement and Non-Hermiticity in Free-Fermion Systems},
journal = {Chinese Physics Letters}
}

@article{Chang2020,
  author = {Chang, Po-Yao and You, Jhih-Shih and Wen, Xueda and Ryu, Shinsei},
  title = {Entanglement spectrum and entropy in topological non-{Hermitian} systems and nonunitary conformal field theory},
  journal = {Phys. Rev. Research},
  volume = {2},
  pages = {033069},
  year = {2020},
  doi = {10.1103/PhysRevResearch.2.033069}
}

@article{Guo2021,
  author = {Guo, Yi-Bin and Yu, Yi-Cong and Huang, Rui-Zhen and Yang, Li-Ping and Chi, Run-Ze and Liao, Hai-Jun and Xiang, Tao},
  title = {Entanglement entropy of non-{Hermitian} free fermions},
  journal = {Journal of Physics: Condensed Matter},
  volume = {33},
  pages = {475502},
  year = {2021},
  doi = {10.1088/1361-648X/ac216e}
}

@article{Lee2022,
  author = {Lee, Ching Hua},
  title = {Exceptional Bound States and Negative Entanglement Entropy},
  journal = {Phys. Rev. Lett.},
  volume = {128},
  pages = {010402},
  year = {2022},
  doi = {10.1103/PhysRevLett.128.010402}
}

@article{Lima2023,
  author = {Lima, L. S.},
  title = {Bipartite entanglement in non-{Hermitian} quantum spin systems},
  journal = {Physica E: Low-dimensional Systems and Nanostructures},
  volume = {148},
  pages = {115659},
  year = {2023},
  doi = {10.1016/j.physe.2023.115659}
}

@article{Lima2025,
  author = {Lima, L. S.},
  title = {Entanglement negativity in non-{Hermitian} {PT}-symmetric models},
  journal = {Physica E: Low-dimensional Systems and Nanostructures},
  volume = {172},
  pages = {116271},
  year = {2025},
  doi = {10.1016/j.physe.2025.116271}
}

@article{Liu2025,
  author = {Liu, Sirui and Jiang, Hui and Xue, Wen-Tan and Li, Qingya and Gong, Jiangbin and Liu, Xiaogang and Lee, Ching Hua},
  title = {Non-{Hermitian} entanglement dip from scaling-induced exceptional criticality},
  journal = {Science Bulletin},
  volume = {70},
  pages = {2929--2932},
  year = {2025},
  doi = {10.1016/j.scib.2025.07.011}
}

@article{Xue2026,
  author = {Xue, Wen-Tan and Lee, Ching Hua},
  title = {Topologically Protected Negative Entanglement},
  journal = {Advanced Science},
  volume = {13},
  number = {3},
  pages = {e13868},
  year = {2026},
  doi = {10.1002/advs.202513868}
}

@article{Zhao2026,
  title = {Entanglement phases and phase transitions in monitored free fermion systems of localization},
  author = {Zhao, Yu-Jun and Huang, Xuyang and Zhang, Yi-Rui and Li, Han-Ze and Zhong, Jian-Xin},
  journal = {Phys. Rev. B},
  volume = {113},
  issue = {6},
  pages = {064301},
  numpages = {14},
  year = {2026},
  month = {Feb},
  publisher = {American Physical Society},
  doi = {10.1103/q1d9-943y},
  url = {https://link.aps.org/doi/10.1103/q1d9-943y}
}

@article{Li2025,
doi = {10.1088/1361-648X/ade7e5},
url = {https://doi.org/10.1088/1361-648X/ade7e5},
year = {2025},
month = {jul},
publisher = {IOP Publishing},
volume = {37},
number = {27},
pages = {273002},
author = {Li, Han-Ze and Zhong, Jian-Xin and Yu, Xue-Jia},
title = {Measurement-induced entanglement phase transition in free fermion systems},
journal = {Journal of Physics: Condensed Matter}
}

@article{Li2024a,
  title = {Emergent entanglement phase transitions in non-Hermitian Aubry-Andr\'e-Harper chains},
  author = {Li, Shan-Zhong and Yu, Xue-Jia and Li, Zhi},
  journal = {Phys. Rev. B},
  volume = {109},
  issue = {2},
  pages = {024306},
  numpages = {9},
  year = {2024},
  month = {Jan},
  publisher = {American Physical Society},
  doi = {10.1103/PhysRevB.109.024306},
  url = {https://link.aps.org/doi/10.1103/PhysRevB.109.024306}
}

@article{Li2024,
  title = {Fate of non-Hermitian free fermions with Wannier-Stark ladder},
  author = {Li, Han-Ze and Wan, Minhui and Zhong, Jian-Xin},
  journal = {Phys. Rev. B},
  volume = {110},
  issue = {9},
  pages = {094310},
  numpages = {14},
  year = {2024},
  month = {Sep},
  publisher = {American Physical Society},
  doi = {10.1103/PhysRevB.110.094310},
  url = {https://link.aps.org/doi/10.1103/PhysRevB.110.094310}
}

@article{Yamamoto2023,
  title = {Localization properties in disordered quantum many-body dynamics under continuous measurement},
  author = {Yamamoto, Kazuki and Hamazaki, Ryusuke},
  journal = {Phys. Rev. B},
  volume = {107},
  issue = {22},
  pages = {L220201},
  numpages = {7},
  year = {2023},
  month = {Jun},
  publisher = {American Physical Society},
  doi = {10.1103/PhysRevB.107.L220201},
  url = {https://link.aps.org/doi/10.1103/PhysRevB.107.L220201}
}

@article{Lunt2020,
  title = {Measurement-induced entanglement transitions in many-body localized systems},
  author = {Lunt, Oliver and Pal, Arijeet},
  journal = {Phys. Rev. Res.},
  volume = {2},
  issue = {4},
  pages = {043072},
  numpages = {10},
  year = {2020},
  month = {Oct},
  publisher = {American Physical Society},
  doi = {10.1103/PhysRevResearch.2.043072},
  url = {https://link.aps.org/doi/10.1103/PhysRevResearch.2.043072}
}

@article{Szyniszewski2019,
  title = {Entanglement transition from variable-strength weak measurements},
  author = {Szyniszewski, M. and Romito, A. and Schomerus, H.},
  journal = {Phys. Rev. B},
  volume = {100},
  issue = {6},
  pages = {064204},
  numpages = {8},
  year = {2019},
  month = {Aug},
  publisher = {American Physical Society},
  doi = {10.1103/PhysRevB.100.064204},
  url = {https://link.aps.org/doi/10.1103/PhysRevB.100.064204}
}

@article{Chahine2024,
  title = {Entanglement phases, localization, and multifractality of monitored free fermions in two dimensions},
  author = {Chahine, K. and Buchhold, M.},
  journal = {Phys. Rev. B},
  volume = {110},
  issue = {5},
  pages = {054313},
  numpages = {10},
  year = {2024},
  month = {Aug},
  publisher = {American Physical Society},
  doi = {10.1103/PhysRevB.110.054313},
  url = {https://link.aps.org/doi/10.1103/PhysRevB.110.054313}
}

\end{document}